\documentclass[a4paper,11pt]{article}
\usepackage{jcappub} 
\usepackage{amsfonts}
\usepackage{amsmath}
\usepackage{amssymb}
\usepackage{bm}
\usepackage{float}
\usepackage{array}
\usepackage{makecell}
\DeclareUnicodeCharacter{2009}{\,}
\usepackage{dcolumn}
\usepackage{bm}
\usepackage{stfloats}

\newcommand{\MSUN}{{\rm M}_{\odot}}

\newcommand{\OmegaB}{\Omega_{\rm b}}
\newcommand{\Omegam}{\Omega_{\rm m}}

\newcommand{\DTB}{\delta T_{\rm b}}
\newcommand{\MHMIN}{M_{\rm h,min}}
\newcommand{\FX}{f_{\rm x}}

\newcommand{\mathbfit}[1]{\bm{#1}}

\title{Light-cone effects on the non-\\Gaussian HI 21-cm signal during Cosmic Dawn}

\author[a]{Iffat Nasreen,}
\author[a,1]{Kanan K. Datta%
\note{Corresponding author},}
\author[b]{Raghunath Ghara,}
\author[c]{Abinash Kumar Shaw,} 
\author[a]{Arnab Mishra,} 
\author[a]{Snehasish Saha} 

\affiliation[a]{Relativity and Cosmology Research Centre (RCRC), Department of Physics, Jadavpur University, Kolkata 700032, India}
\affiliation[b]{Department of Physics, Indian Institute of Technology- Kharagpur, West Bengal, India - 721302.}
\affiliation[c]{Max Planck Institute for Astrophysics, 85748 Garching, Germany}
\emailAdd{kanankdatta.physics@jadavpuruniversity.in}

\begin{document}
\abstract{The significant non-Gaussianity of the cosmological HI 21-cm signal during Cosmic Dawn (CD), arising from the emergence of large Ly$\alpha$-coupled and X-ray-heated regions, makes its bispectrum and skewness promising probes of the epoch. However, the 21-cm signal evolves rapidly during CD, driven by the successive emergence of Ly$\alpha$ coupling, X-ray heating, and reionization. Consequently, an observed 3D volume inevitably encompasses signals originating from different stages of this evolution. In this work, we investigate the impact of this so called light-cone (LC) effect on the skewness and bispectrum of the HI 21-cm signal using numerical simulations. We consider scenarios that cover weak, moderate, and strong X-ray heating, with the sources hosted by massive and less massive dark matter haloes. Our results show that the probability distribution
functions (PDFs) of the HI differential brightness temperature generally exhibit broader distributions in 3D LC volumes due to contributions from different evolutionary stages along the line of sight (LoS). We also find that the LC effect can modify the skewness by several tens of percent up to nearly $150\%$, depending on the astrophysical model and the evolutionary stage of CD. Furthermore, during periods of rapid evolution, the magnitude of the LC bispectrum at large scales is, in most cases, suppressed compared to the coeval result for both equilateral and squeezed-limit configurations. The suppression can range from tens of percent up to factors of $\approx 12$, $25$, and $50$ for the weak, moderate, and strong X-ray heating models, respectively.
We further find that, compared to the coeval case, LC effects generally shift the onset of positive bispectrum values to higher redshifts, extend the positive feature over a broader redshift range, and delay the subsequent transition to negative values. These findings demonstrate that the LC effect can alter the bispectrum in a way that may affect the interpretation of the underlying astrophysical processes during CD.}

\maketitle
\raggedbottom

\section{Introduction}
\label{sec:intro}

The Cosmic Dawn (CD) and Epoch of Reionization (EoR) are important chapters in the history of the evolution of our universe. It was during this period that the first luminous sources appeared, gradually illuminating, heating, and ionizing the previously dark, cold and neutral universe \citep{Pritchard2012, Bera2023}. The redshifted HI 21-cm line provides a unique probe of this epoch as its differential brightness temperature ($\DTB$) is sensitive to the underlying density, ionization and spin-temperature fluctuations of the intergalactic medium (IGM). Significant observational efforts are underway to detect the 21-cm signal using radio interferometers such as the Low Frequency Array \citep[LOFAR\footnote{\url{http://www.lofar.org/}};][]{lofar_25,lofar_3c196}, the upgraded Giant Metrewave Radio Telescope \citep[uGMRT;][]{Ghosh2012, tge_gmrt,ugmrt_2}, the Murchison Widefield Array \citep[MWA\footnote{\url{https://www.mwatelescope.org/telescope/}};][]{nunhokee2025limits21cmpower,tge_mwa}, the Hydrogen Epoch of Reionization Array \citep[HERA\footnote{\url{https://reionization.org/}};][]{2017PASP..129d5001D, HERA:2022wmy} and the New Extension in Nançay Upgrading LOFAR \citep[NenuFAR\footnote{\url{https://nenufar.obs-nancay.fr/en/homepage-en/}};][]{munshi2024} along with the upcoming Square Kilometre Array \citep[SKA\footnote{\url{http://www.skatelescope.org/}};][]{Mellema2013, cdscienceworkinggroup2026overview21cmexperimentshigh}. These experiments primarily aim to measure the statistical quantities of the redshifted 21-cm signal, particularly its power spectrum and higher-order statistics to constrain the properties of the first luminous sources and the evolution of the IGM during CD and EoR.

The power spectrum has been extensively used to quantify the two-point correlations of the HI 21-cm signal \citep{Mellema06, Mesinger2007, Datta2007}. However, the highly non-linear and spatially inhomogeneous processes governing the evolution of the IGM introduce significant non-Gaussian features in the 21-cm signal, which cannot be fully characterized by the power spectrum alone. The skewness and bispectrum, the latter being the Fourier counterpart of the three-point correlation function, have been used to quantify the non-Gaussian nature of the HI 21-cm signal during CD and EoR \citep{Bharadwaj_2005, Harker_2009, Shimabukuro_2016,  fft_estimator, Majumdar_2018}. Bispectrum is sensitive to the mode coupling induced by the underlying astrophysical processes and can therefore provide additional information about the morphology and evolution of the 21-cm signal \citep{Majumdar_2020, Hutter_2019,  Saxsena_2020, watkinson2021, raste2024, Noble24}. It has also been shown that the bispectrum provides tighter constraints on the EoR parameters compared to the power spectrum \citep{shimabukuro17, Tiwari_2022}.  There have also been recent efforts to measure the HI 21-cm bispectrum using MWA observations \citep{trott2019}, yielding upper and lower limits on the bispectrum at $z=8.2$ \citep{Gill2025b, Gill2026, sirajul26}.

The 21-cm signal observed at different frequencies originates from different cosmic times. Consequently, an observational volume spanning a finite frequency bandwidth does not represent the signal at a single cosmic epoch. Instead, it contains contributions from different redshifts over which the ionization and thermal states of the IGM as well as the properties of the underlying sources can evolve considerably. This effect, which is commonly referred to as the light-cone (LC) effect \citep{Barkana_2006, Datta2012a}, is
an inherent feature of the observed 3D 21-cm signal. This effect has considerable affects on the power spectrum, bispectrum and other statistical quantities \citep{Datta_2014, zawada14, Ghara_2015b,  Mondal_2017, Shaw_2023} and, therefore, needs to be incorporated
into theoretical modelling to obtain a realistic interpretation of its statistical properties \citep{Laplante14}.

The impact of the LC effect on the 21-cm bispectrum has been investigated previously \citep{mondal_EoR_bisp}. Their study demonstrated that the LC effect produces detectable changes in the squeezed-limit bispectrum.  However, the study focuses on the 21-cm signal during the EoR, a period in which spin temperature effects become negligible and the signal is predominantly governed by the ionization of neutral hydrogen. The non-Gaussian 21-cm signal from Cosmic Dawn using the bispectrum has been analyzed in \citep{kamran2021} based on coeval simulations only, ignoring the LC effect.

The importance of the LC effect is particularly pronounced during CD \citep{Ghara_2015b}. The emergence of large Ly$\alpha$-coupled and X-ray-heated regions around the first luminous sources significantly enhances the non-Gaussianity of the HI 21-cm signal during CD \citep{Nasreen_2025}.  This enhanced non-Gaussian signal also evolves rapidly and dramatically due to the successive emergence of Ly-$\alpha$ coupling, X-ray heating, and reionization over a relatively short period. Such a rapid evolution of the HI 21-cm signal and its non-Gaussianity makes CD particularly interesting for investigating LC effects on the 3D non-Gaussian signal. Moreover, it has also been shown that the bispectrum can change sign a few times as a function of redshift during CD and reionization. These sign changes can be used to reliably extract valuable information about the underlying physical processes governing these epochs \citep{Kamran2020}. The possible impact of the LC effect on the sign reversal would be worth studying.

In this paper, we investigate the impact of the LC effect on the HI 21-cm bispectrum and skewness from CD. We consider different CD scenarios by varying the X-ray heating efficiency and the minimum halo mass hosting the luminous sources, thereby exploring a range of possible evolutionary histories of the IGM. We simulate the CD HI 21-cm signal while self-consistently accounting for the spin temperature. We also account for the effects of a large HI 21-cm optical depth on the differential brightness temperature—an effect that is often ignored, but can become important during the CD \citep{datta2022, Nasreen_2025}. We focus on both equilateral and squeezed-limit triangle configurations to examine how the LC effect modifies the bispectrum across different spatial scales. In particular, we investigate impact on the  bispectrum amplitude and sign reversals. We also examine how the LC effects depend on the underlying astrophysical processes.

The paper is organized as follows. In Section \ref{sec:2}, we describe the fundamentals of the cosmological HI 21-cm signal and numerical simulations of the signal. In Section \ref{sec:3}, we discuss the methodology to construct the light-cone box. In Section \ref{sec:4}, we present our results. In Section \ref{sec:4.1}, we show the impact of the LC effect on the probability distribution function (PDF) of $\DTB$. Section \ref{sec:4.2} presents the redshift evolution of the light-cone and coeval skewness. In Section \ref{sec:4.3}, we study the redshift evolution of the bispectrum for two different triangle configurations and the comparison between LC and coeval estimates. Next we discuss the impact of light-cone effects on sign reversals of bispectrum in Section \ref{sec:4.4}. Finally, in Section \ref{sec:5}, we summarize our results.

Throughout this work, we adopt a flat $\Lambda$CDM cosmological model with the following parameter values: $\Omega_{\rm b}=0.044$, $\Omega_{\rm m}=0.27$, $h=0.7$
and a present day CMBR temperature of $2.725$ K. These parameter values are consistent with the WMAP results \citep{Hinshaw_2013} and fall within the uncertainties of the Planck measurements\citep{2014}.

\section{HI 21-cm signal and its modelling during Cosmic Dawn}
\label{sec:2}
This section presents the fundamental equations describing the HI $21$-cm signal, along with a brief overview of the simulations used in this study.

The $\DTB$ corresponding to the redshifted HI $21
$-cm signal relative to the cosmic microwave background radiation (CMBR) can be written as \citep{rybicki},
\begin{equation}
\begin{centering}
\DTB({\bf n},z)=\frac{T_S({\bf n},z) -T_\gamma(z)}{1+z}\left[1-\exp\{-\tau({\bf n},z)\}\right],
\end{centering}
\label{eq:exact}
\end{equation}
where $T_S({\bf n},z)$, $T_\gamma({\bf n},z)$ and $\tau({\bf n},z)$ denote the spin temperature, cosmic microwave background radiation (CMBR) temperature, and optical depth, respectively. Here n denotes the LoS direction and z is the redshift. The HI 21-cm optical depth can be written as,
\begin{equation}
\begin{aligned}
\tau(\mathbf{n},z) ={}& 27\times 10^{-3}
\left[1+\delta_{\mathrm{b}}(\mathbf{n},z)\right]
\frac{x_{\mathrm{HI}}(\mathbf{n},z)}{T_S(\mathbf{n},z)}
\left(\frac{\Omega_{\mathrm{b}}h^2}{0.023}\right)
\left(\frac{0.15}{\Omega_{\mathrm{m}}h^2 \times 10}\right)^{1/2}
(1+z)^{3/2},
\end{aligned}
\label{eq:tau}
\end{equation}
with $x_{\rm HI}$ and $\delta_{\rm b}$ being the neutral Hydrogen fraction and baryonic overdensity respectively.

We simulate the HI $21$-cm signal using the semi-numerical code {\sc grizzly}. The code is based on a one-dimensional radiative transfer scheme and requires three primary inputs: the underlying matter density and velocity field, a halo catalog, and astrophysical source model (see \citep{Ghara_2015}, \citep{ghara18} for further details). The simulations are performed in a cubic box of comoving length $714.29$ Mpc, resolved with $600^3$ grids, corresponding to a spatial resolution of $1.19$ Mpc. The minimum mass of Dark matter haloes available in the simulation is $10^9$ $\MSUN$. The stellar mass within each halo is assumed to scale as,\begin{equation}
M_*=f_* (\frac{\OmegaB}{\Omegam}) M_{\rm h},
\end{equation}
where the star formation efficiency is fixed at $f_*=0.03$. We consider two key astrophysical parameters: the minimum dark matter halo mass $M_{h,\min}$ and the X-ray efficiency parameter $\FX$. The parameter $M_{h,\min}$ is the minimum dark matter halo mass capable of hosting sources emitting Ly-$\alpha$, X-ray, and ionizing photons. We consider $M_{h,\min} = 10^9$ and $10^{10}\, \MSUN$ in our study here. $\FX$ is the X-ray heating efficiency parameter which determines the X-ray emission rate per unit stellar mass, set as $f_{\rm x} \times 10^{42}\ \mathrm{s}^{-1}\ \MSUN^{-1}$. We explore values $\FX = 0.1$, $46.4$, and $1000$. The spin temperature is computed as,
\begin{equation}
T_S^{-1} = \frac{T_\gamma^{-1} + x_\alpha \, T_k^{-1}}{1 + x_\alpha},
\end{equation}
where $T_k$ is the IGM kinetic temperature.  $x_\alpha$ is the Ly-$\alpha$ coupling coefficient which is determined from the Ly-$\alpha$ flux around sources. The ionization, temperature, and Ly-$\alpha$ fields are obtained by solving coupled one-dimensional radiative transfer equations around individual sources and embedding these profiles into the cosmological density field. Using these ingredients, we generate 3D maps of $x_{\mathrm{HI}}$, $T_k$ and $T_S$, and subsequently construct $\delta T_{\rm b}$ maps across multiple redshifts spanning the CD. Each simulated cube corresponds to a specific redshift; these are known as coeval cubes. The details of these simulations are discussed in \citep{Nasreen_2025}.

The six scenarios considered here include low, moderate, and strong X-ray heating by both massive and less massive sources, thereby capturing the range of possible scenarios during CD. Models with higher X-ray efficiency and more massive sources generate an HI 21-cm signal that evolves rapidly with redshift, whereas models with low X-ray efficiency and less massive sources result in a more slowly evolving signal.

\section{Incorporating the Light-cone effect}
\label{sec:3}

A coeval simulation cube, in which the entire volume is evaluated at a single redshift, does not fully represent an observed volume over a finite frequency bandwidth. In an actual observation, different positions along the LoS correspond to different redshifts and hence to different stages of the evolution of the IGM. We, therefore, incorporate the LC effect along the LoS (in our case, we take the z-axis as the LoS direction) in our simulated coeval 21-cm brightness-temperature fields.

In our simulations, we simulate $23$ coeval cubes spanning the redshift range $10.1 \leq z \leq 17.8$. The corresponding comoving radial distances range from $\approx 9820$ cMpc to $10,970$ cMpc. We construct the LC by first calculating the redshift of each 2D slice along the LoS according to its comoving distance from the first slice. The first slice of the constructed LC is the first 2D slice extracted from the lowest-redshift coeval simulation ($z=10.1$). The subsequent 2D slices in the LC simulation are placed at intervals corresponding to the spatial resolution of the simulation.  Thus, the comoving distance of the $(p-1)$-th LC slice from the starting slice is,
\begin{equation}
    r_p=r_0+p\,\Delta r,
\end{equation}
where \(r_0=D_{\rm c}(z=10.1)\) is the comoving distance of the first 2D slice which is $\approx 9820$ cMpc. The spatial resolution of the simulation is $\Delta r = 1.19$ cMpc. The redshift \(z_p\) corresponding to each 2D LC slice is then obtained by solving,
\begin{equation}
    D_{\rm c}(z_p)=r_p=\int_{0}^{z_p} \frac{c}{H(z)}\,\mathrm{d}z,
\end{equation}
Consequently, the redshift increases continuously along the LoS as we move further from the first slice.  Once the redshift of each LC slice is determined, the corresponding 21-cm brightness-temperature field for each 2D slice is constructed from the available coeval simulations. For `pth' LC slice whose redshift $z_p$ lies between two consecutive coeval simulations i.e., $z_i < z_p < z_{i+1}$, the corresponding 21-cm brightness-temperature slice is obtained by linear interpolation between the slices of the coeval simulations at redshifts \(z_i\) and \(z_{i+1}\) i.e.,
\begin{equation}
    \delta T_{\rm b}({\bf{n}}, z_p)=(1-w)\,\delta T_{\rm b}({\bf{n}}, z_i)+w\,\delta T_{\rm b}({\bf{n}}, z_{i+1})
\end{equation}
where, $w=\frac{z_p-z_i}{z_{i+1}-z_i}$. 

\begin{figure}[htbp]
\includegraphics[width=\textwidth]{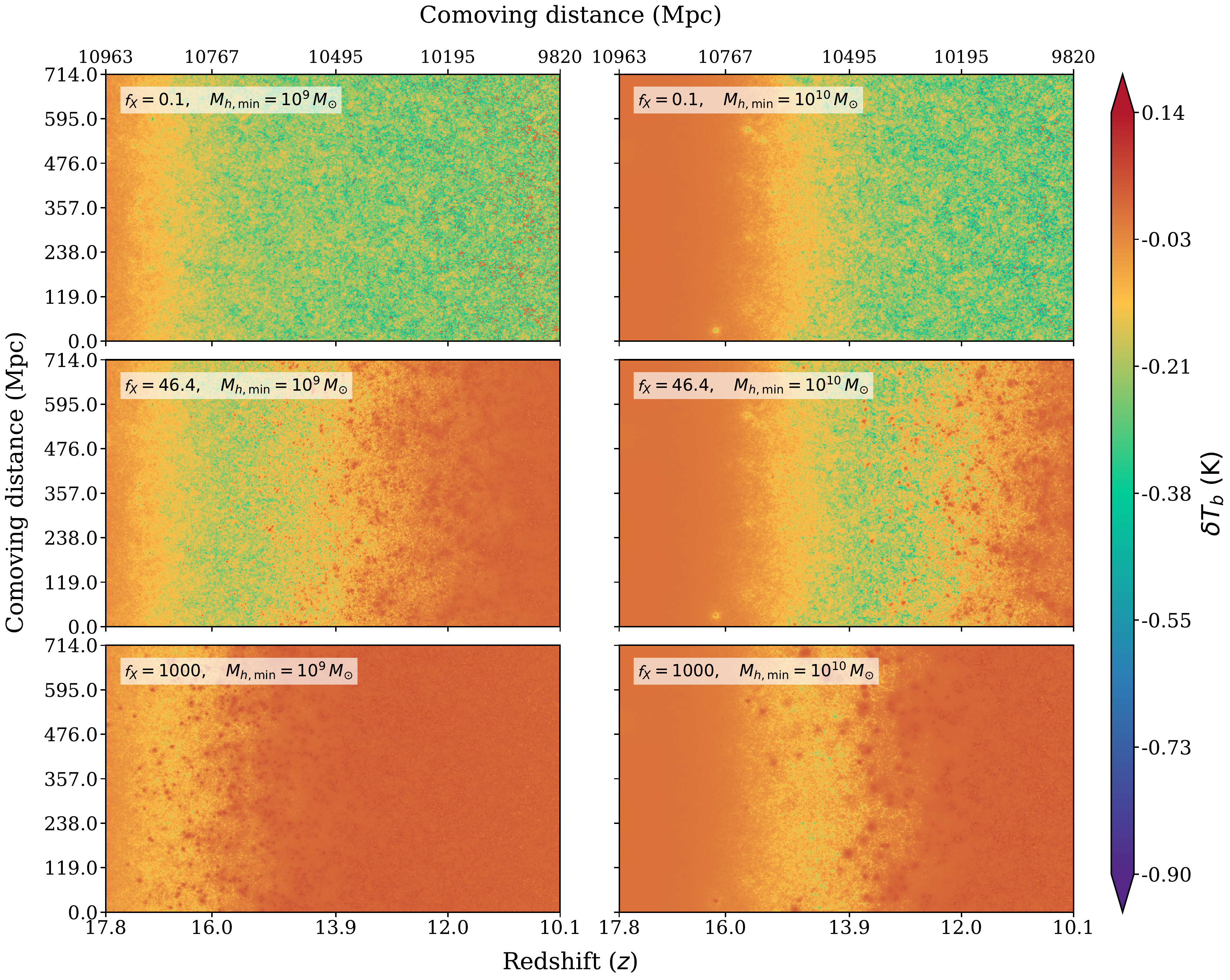}
\caption{Simulated LC maps of $\DTB$ for all the six different CD scenarios. The lower and upper x-axes show the redshift and the corresponding comoving distance in cMpc along the LoS, respectively. The y-axis represents the comoving size of one spatial axis of simulated  box.}
\label{fig:lc_model}
\end{figure}

Since, the coeval simulation contains $600$ slices, constructing a LC box with a larger number of slices requires periodically repeating the spatial slices of coeval simulation box, following the periodic boundary conditions. Therefore, for $p>600$  the spatial slice index is wrapped around using the periodic boundary conditions, while the comoving distance and corresponding redshift continue to increase along the LoS. The above procedure results in a 3D LC simulation in which the 21-cm brightness-temperature field evolves continuously with redshift along the LoS. We simulate the LC simulations for all our CD models which are shown in the Fig.\ref{fig:lc_model}. The resulting LC simulations are subsequently used to investigate the impact of LC effect on the 21-cm bispectrum and skewness. We see that the $\delta T_{\rm b}$ evolves slowly in the model with $\FX=0.1$ and $M_{\rm h, min}=10^9 \, \MSUN $. The signal evolves very rapidly in the model with \(\FX=1000\) and \(M_{\rm h,min}=10^{10}\,\MSUN\), in which all three major physical processes, namely, Ly-\(\alpha\) coupling, X-ray heating, and partial ionization, occur within the redshift range \(10 < z < 18\). The other models exhibit intermediate behaviour. 

We calculate different statistical quantities such as skewness and bispectrum using these LC simulations, which are described in Section \ref{sec:4}. These quantities are evaluated over the redshift range \(12<z<14.7\) using the full $600^3$ simulation boxes. Since the $600$ slices are not available along LoS beyond this redshift range in the LC simulation box, we carried out the analysis up to $z=11.3$ and $16$ using the available $600\times600\times300$ simulation boxes, with only $300$ slices along the LoS. Here, we divide the boxes into four sub-cubes of dimensions $300^3$ and calculate the statistical quantities for each sub-cube. We then take the average over the four sub-cubes as the final result. For the coeval analysis, we similarly divide each $600^3$ box into eight sub-cubes of dimensions $300^3$ beyond the redshift range \(12<z<14.7\) and average the corresponding statistical quantities.

\section{Results}
\label{sec:4}

\subsection{HI differential brightness temperature distribution }
\label{sec:4.1}

\begin{figure}[htbp]
\includegraphics[width=\textwidth]{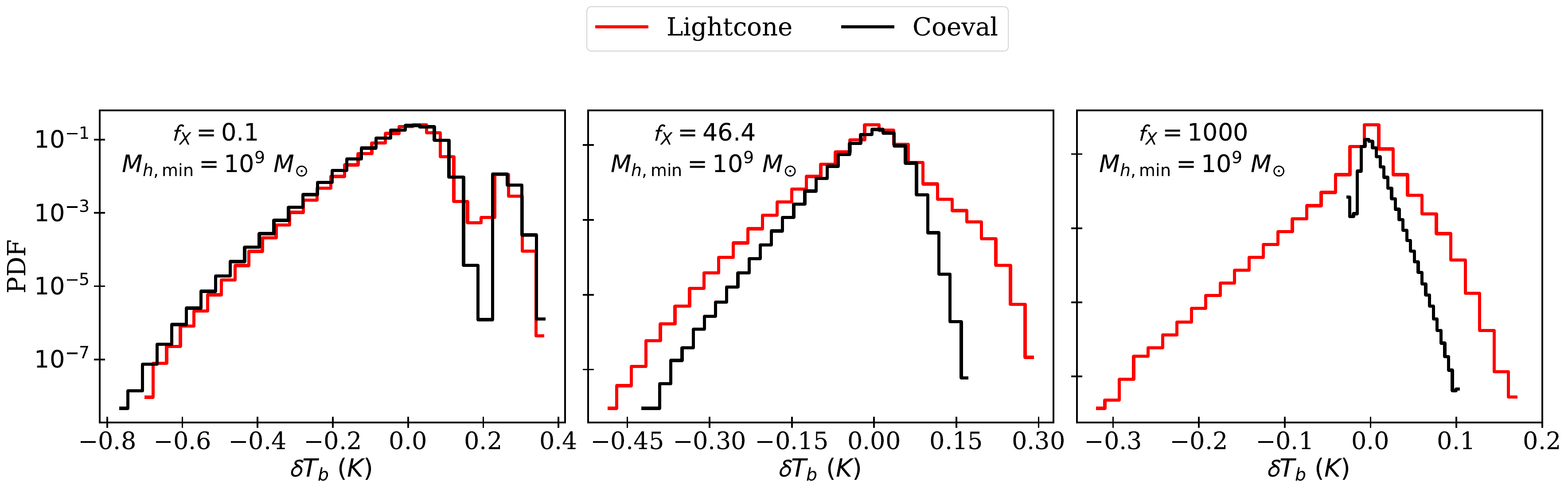}

    \caption{Probability distribution function (PDF) of simulated LC and coeval $\DTB$ for models with $\FX=0.1$, $\MHMIN=10^9$\ $\MSUN$ (left);  $\FX=46.4$, $\MHMIN=10^{9}$\ $\MSUN$ (middle) and $\FX=1000$, $\MHMIN=10^{9}$\ $\MSUN$ (right), all at redshift $z=12.3$.
    }
    \label{fig:PDF}
\end{figure}

Fig.~\ref{fig:PDF} shows the PDFs of the simulated 21-cm $\DTB$ for the LC and coeval cubes at a central redshift of $z=12.3$, for three different models with varying X-ray heating efficiencies: $\FX=0.1,\ \MHMIN=10^9 \, \MSUN $, $\FX=46.4,\ \MHMIN=10^9 \, \MSUN$, and $\FX=1000,\ \MHMIN=10^9 \, \MSUN$. For the low X-ray efficiency model with $\FX=0.1$ the LC and coeval PDFs exhibit broadly similar and negatively skewed distribution, except towards positive tail where the LC $\DTB$ distribution has larger probable positive values. The coeval PDF exhibits a bimodal feature, which becomes considerably smoother in the LC PDF as LC cube samples different stages of evolution along the LOS. For the model of moderate X-ray efficiency $(\FX=46.4)$ we can see a more noticeable difference in the positive and negative tails where the LC $\DTB$ distribution is more wider compared to the coeval one. However, both PDFs are negatively skewed. In the high X-ray efficiency model $(\FX=1000)$ we can see the LC $\DTB$ distribution remains negatively skewed whereas, the coeval one becomes positively skewed.  As discussed earlier, in this model, the HI 21-cm signal evolves more rapidly with redshift, with Ly-\(\alpha\) coupling, X-ray heating, and partial ionization occurring within the redshift range \(10 < z < 18\). A single observational volume includes both cold, Ly-$\alpha$-coupled and X-ray heated regions, thereby broadening the $\delta T_{\rm b}$ PDF towards both ends of the distribution. On the other hand, in the corresponding coeval $\DTB$ distribution, the IGM gets almost entirely heated for this high X-ray efficiency model at this redshift. This makes the signal positively skewed. In general, we see that the PDFs are broadened in LC simulations compared to their corresponding coeval simulations. 

\subsection{Redshift evolution of light-cone and coeval skewness}
\label{sec:4.2}

The skewness of the $21$-cm brightness-temperature distribution is a one-point statistic that provides a measure of non-Gaussianity of the underlying signal. The emergence and growth of spatially inhomogeneous regions associated with Ly-$\alpha$ coupling and X-ray heating substantially boost the non-Gaussianity of the 3D HI 21-cm brightness-temperature distribution. The LC effect, which mixes signal from a wide range of redshifts, is expected to affect the non-Gaussian signal during the CD considerably.  In this section, we study how the LC effect impacts the skewness at different stages of CD for different scenarios.

\begin{figure}[htbp]
    \includegraphics[width=\textwidth]{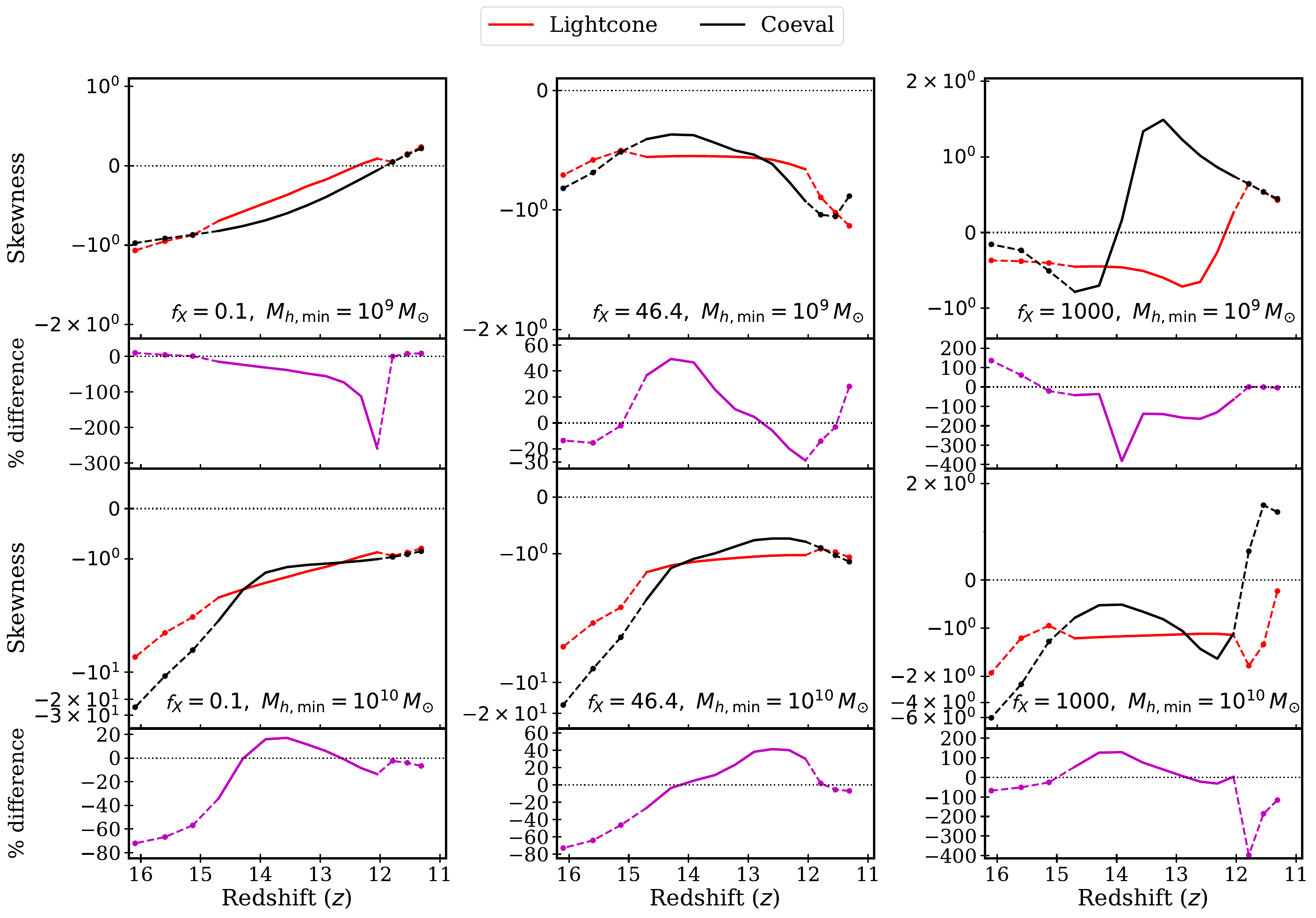}
    \caption {The first and third rows show redshift evolution of skewness for both the LC (red curves) and coeval (black curves) 21-cm $\DTB$ for all the CD scenarios.  The second and fourth represent the percentage difference between the two. The dashed lines indicate results obtained using the sub-boxes of size $300^3$.}
    \label{fig:skew}
\end{figure}

In Fig.\ref{fig:skew} the first and third rows show the evolution of skewness with redshift for both the LC and coeval cubes for all our CD models. The second and fourth show the percentage change in the LC skewness with respect to coeval ones. For the $f_X=0.1$ model with $\MHMIN=10^9\ \MSUN$, the LC and coeval skewness show a broadly similar evolutionary trend. For this low X-ray heating model, the evolution of the 21-cm signal over the redshift range considered is primarily governed by Ly-$\alpha$ coupling, as the strength of X -ray heating is small. We can see that at redshifts $z\lesssim 15$, the magnitude of the skewness in coeval $\DTB$ decreases more rapidly as the Ly-$\alpha$ coupling becomes increasingly widespread and approaches saturation, whereas for the LC case, we can see the skewness evolves more smoothly. Afterwards, they gradually approach zero towards lower redshift and becomes positive. Moreover, the magnitude of the LC skewness is suppressed compared to that of the coeval skewness.  Since, the LC field samples different stages of this evolution along the LoS, the rapid variation in the coeval skewness is smoothed out in the LC case, resulting in a more gradual evolution and a substantial difference in the skewness over the redshift window $z=15$ to $12$. The percentage change in this model can go up to $\approx100\%$ at $z=12.3$, except near the transition region where calculating the percentage difference is not meaningful. With $\MHMIN=10^{10}\, \MSUN$, the difference is more visible at high redshift, where the coeval skewness is more negative than the LC value. At this halo mass threshold, only a small number of halos have formed at high redshift, so the coeval $\DTB$ field is dominated by a few rare, strongly Ly-$\alpha$ coupled regions in a CMBR-coupled zero $\DTB$ background. This makes the coeval skewness a large negative value. The LC, however,  weakens the extreme skewness seen in the coeval case. At $z\approx16$, the LC skewness is about four times smaller in magnitude than the coeval skewness for this model. As redshift decreases, the two curves gradually converge. The percentage change in skewness for this model can go up to $\approx70\%$ at $z=16$. 

For the $\FX=46.4,\ \MHMIN=10^9\, \MSUN$ model, the LC effect on the skewness is more pronounced. In the coeval case, the magnitude of skewness decreases from redshift $z \approx 18$ till $\approx 14$ \citep{Nasreen_2025}, followed by a relatively rapid increase towards lower redshift. This behavior is associated with the increasing importance of X-ray heating, which changes the spatial distribution of $\DTB$ as heated regions progressively develop and expand within the Ly-$\alpha$ coupled IGM. In contrast, the LC skewness is smoothed out and evolves much more smoothly and does not exhibit the pronounced minimum seen in the coeval case. 
The evolution for $\FX=46.4, \MHMIN=10^{10} \, \MSUN$ is also similar to the $\FX=46.4, \MHMIN=10^{9} \, \MSUN$ model with all the processes starting to impact the IGM at later stages. 
The percentage change in skewness for models ($\FX=46.4, \MHMIN=10^{9} \, \MSUN$), ($\FX=46.4, \MHMIN=10^{10} \, \MSUN$) can go up to $50\%$ and $75\%$ at $z\approx14$ and $16$ respectively. 

 The difference between the LC and coeval case is even more pronounced for $\FX=1000$. With the $\MHMIN=10^{9}\ \, \MSUN$ model, the coeval $\DTB$ skewness changes rapidly from negative to positive values around $z\approx14$, reaching a maximum of about $1.8$ near $z=13$. In contrast, the LC $\DTB$ skewness remains negative from the beginning up to redshift $z = 12$ and becomes positive only at a lower redshift at $z\lesssim12$. This difference indicates that the rapid evolution associated with the growth and overlap of heated regions is strongly smoothed out in the LC simulation. Both the LC and coeval $\DTB$ skewness converges only at lower redshift $\approx11.8$ when widespread heating occurs and almost becomes saturated. A similar behavior is seen for $\MHMIN=10^{10}\ \, \MSUN$ with $\FX=1000$. The coeval skewness changes rapidly and becomes positive at lower redshift, whereas the LC curve evolves more gradually and tends toward zero. 
 The percentage change in skewness for both the models ($\FX=1000, \MHMIN=10^{9} \, \MSUN$) and ($\FX=1000, \MHMIN=10^{10} \, \MSUN$) can go up to $ \approx 140\%$ and $ \approx 150\%$ at $z\approx16$ and $14$ respectively, except at transition redshift.

An important feature of these results is that the LC effect depends strongly on how rapidly the spatial structure of the 21-cm signal changes with redshift. When the evolution is gradual, neighbouring regions along the LoS have similar statistical properties, and the LC and coeval results remain close. When the evolution is rapid, the LC combines significantly different stages of the signal, leading to a smoother evolution of the skewness and reducing the amplitude of sharp features.
 
\subsection{Redshift evolution of light-cone and coeval bispectrum}
\label{sec:4.3}

The bispectrum is the lowest-order $3$-point statistics sensitive to the non-Gaussianity. For the brightness temperature fluctuation field $\delta T_{\rm b}(\mathbf{x})$ within a volume $V$, the bispectrum is defined as,
\begin{equation}
\delta^{\rm K}_{\rm 3D}(\mathbfit{k}_1+\mathbfit{k}_2+\mathbfit{k}_3)\,
B(\mathbfit{k}_1,\mathbfit{k}_2,\mathbfit{k}_3)
=
V^{-1}
\left\langle
\Delta_{\rm b}(\mathbf{k}_1)
\Delta_{\rm b}(\mathbf{k}_2)
\Delta_{\rm b}(\mathbf{k}_3)
\right\rangle ,
\end{equation}
where $\Delta_{\rm b}(\mathbf{k})$ is the Fourier transform of $\delta T_{\rm b}(\mathbf{x})$. 

We estimate the bispectrum using the FFT-based fast estimator of \citep{Shaw_2021}. The triangle configurations are characterized using shape parameters
\begin{equation}
\mu = -\frac{\mathbf{k}_1 \cdot \mathbf{k}_2}{k_1 k_2},
\qquad
t = \frac{k_2}{k_1},
\end{equation}
where $\mu$ is the cosine of the angle between $\mathbf{k}_1$ and $\mathbf{k}_2$, and $t$ is the ratio of the two sides. Following \citep{Bharadwaj_2020}, we impose
\begin{equation}
k_1 \geq k_2 \geq k_3,
\qquad
0.5 \leq (t,\, \mu) \leq 1,
\qquad
2\mu t \geq 1,
\end{equation}
to uniquely define the triangle shapes. The $k$-space is divided into 6 logarithmically spaced spherical shells for the bispectrum estimation.

In this work, we focus on the equilateral ($k_1=k_2=k_3$) and squeezed-limit ($\mathbfit{k}_1 \approx -\mathbfit{k}_2$, $\mathbfit{k}_3 \approx 0$) triangle configurations. We study the redshift evolution of the spherically averaged dimensionless bispectrum, $\Delta^{3}(\mathbfit{k}_1,\mu,t)={k_1}^3{k_2}^3B(\mathbfit{k}_1,\mathbfit{k}_2,\mathbfit{k}_3)/(2\pi^2)^2$ \citep{Majumdar_2020}
at two representative scales, $k_1=0.24\,{\rm Mpc}^{-1}$ and $k_1=1.4\,{\rm Mpc}^{-1}$.

\begin{figure}[htbp]
\centering
\includegraphics[width=\textwidth]{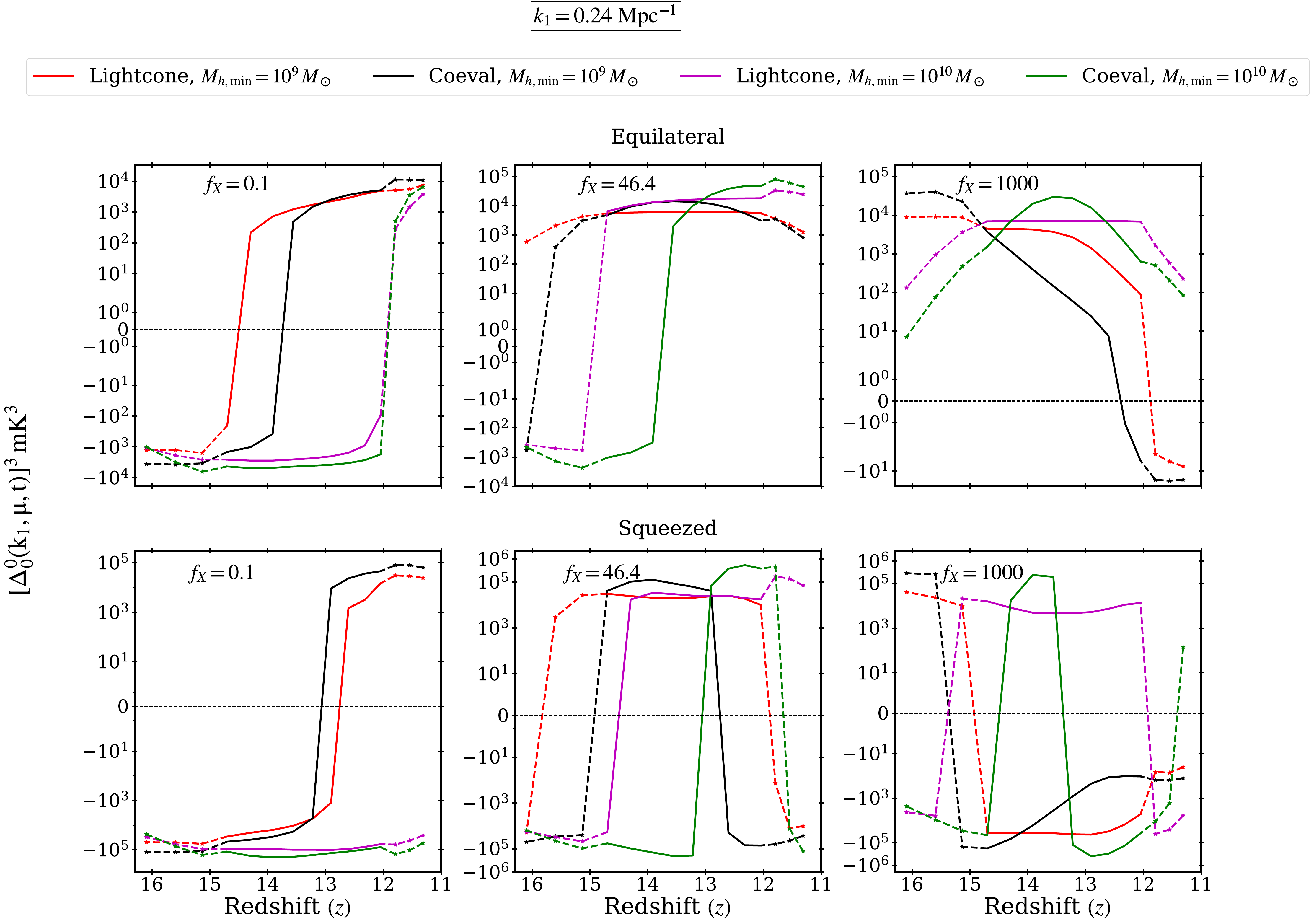}
\caption{Redshift evolution of LC and coeval bispectrum of $21$-cm $\DTB$ signal for all CD scenarios at the scale $k_1=0.24\, {\rm Mpc}^{-1}$. The top panel in the figure shows the bispectrum for the equilateral triangle configuration, whereas the bottom panel shows the same for the squeezed-limit triangle configuration. In the figure, the red and black lines represent the LC and coeval bispectra, respectively, for $\MHMIN=10^9 \, \MSUN$, while the magenta and green lines represent the same for $\MHMIN=10^{10}\, \MSUN$. The solid lines represent the results obtained using the $600^3$ simulation boxes, while the dashed lines represent the corresponding results obtained using sub-boxes of size $300^3$.}
\label{fig:bisp_k1_0.24}
\end{figure}

 In Fig.\ref{fig:bisp_k1_0.24}, we plot the redshift evolution of bispectrum both for LC and coeval simulations at $k_1 = 0.24 \, {\rm Mpc}^{-1}$ for all our CD scenarios. The top and bottom panels of the figure show the bispectrum evolution for the equilateral and squeezed-limit triangle configurations, respectively. We see that for the $\FX=0.1$ model, where the X-ray heating is relatively weak, $\Delta^{3}(\mathbfit{k}_1,\mu,t)$ is initially highly negative for both LC and coeval $\DTB$ simulations. This is because, at high redshifts, the nature of the 21-cm signal is primarily governed by a few large Ly-$\alpha$ coupled regions. As Ly-$\alpha$ coupling saturates and becomes widespread in the IGM, the magnitude of the bispectrum decreases. At later stages, when X-ray heating starts and dominates, the bispectrum becomes positive. The impact of the LC effect on the bispectra depends on the triangle configuration. For the equilateral triangle configuration with the model $\MHMIN=10^9\ \, \MSUN$, the LC bispectrum crosses zero and becomes positive at a higher redshift of $z\approx14.5$, compared to the corresponding coeval case, where the transition occurs at $z\approx13.5$. In contrast, for the squeezed-limit triangle configuration with the same minimum halo mass model, the coeval bispectrum crosses zero first at $z\approx 13$, while the LC bispectrum becomes positive at $z\approx12.5$. With the $\MHMIN=10^{10}\, \MSUN$ model for the equilateral triangle configuration, both the LC and coeval bispectra become positive around $z\approx12$, whereas in the squeezed case both the bispectra remain negative for the entire redshift range. 
 
 The difference in the impact of the LC effect on the bispectrum between two triangle configurations arises from the distinct Fourier-space correlations they probe. The equilateral configuration involves three modes of equal scales and is therefore sensitive to the evolution of the bispectrum on that particular characteristic scale. During the transition from the Ly-$\alpha$ dominated stage to the X-ray heating dominated stage, heated regions first appear locally around the sources while much of the surrounding IGM is still cold. These structures, therefore, provide a positive bispectrum on the characteristic scale of the equilateral triangle for the coeval case at  $z\lesssim13.5$. However, the LC volume centered around $z=14.5$ combines different stages of its evolution, including the heated regions of later stages which  have already grown substantially. These large heated regions in the LC volume boosts the bispectra above zero at earlier redshift $z=14.5$ for this scenario.

For the squeezed-limit configuration, the bispectrum probes the correlation between a very large-scale mode and two small-scale modes of equal wavenumber. Since $\FX=0.1$ corresponds to relatively inefficient and slow X-ray heating, the very large-scale heated structures appear much late which results in a shift in the transition of the coeval bispectrum from negative to positive value at lower redshift compared to the equilateral one at around $z\approx13$. In the LC case, which incorporates the earlier Ly-$\alpha$ coupled regions along with the slowly evolved heated regions, the large-scale fluctuation $\Delta_b(\mathbf{k})$ remains negative for longer compared to the coeval case. Therefore, the squeezed LC bispectrum remains negative for longer and becomes positive around $z\approx12.5$. For the $\FX=0.1,\ \MHMIN=10^{10} \MSUN$ model,  both the coeval and LC bispectra remain negative for a longer period and become positive at a low redshift around $z\approx 12$ for the equilateral triangle configuration, whereas in the squeezed-limit case, both remain negative throughout the entire period of evolution. In addition to altering the redshift of the negative-to-positive bispectrum transition, the LC effect also, in most cases, suppresses the bispectrum amplitude. For example, the LC bispectrum can be suppressed by a factor of up to $\approx3$ for the equilateral-triangle configuration in this low X-ray efficiency model at large scales. For the squeezed-triangle configuration, this suppression factor can be as high as $\approx 10$. 

For the $\FX=46.4,\MHMIN=10^9 \, \MSUN$ model, the evolution is substantially different from that of the $\FX=0.1,\MHMIN=10^{9} \, \MSUN$ case because the X-ray heating is comparatively more efficient. The stronger X-ray emission causes the thermal state of the IGM to evolve more rapidly, with the emergence of heated regions exerting a dominant influence on the 21-cm fluctuations. Consequently, the bispectrum becomes positive at much earlier stages than in the low X-ray heating case for both triangle configurations. 

In the above scenario, the LC bispectrum remains comparatively smooth over the redshift range shown, whereas the coeval bispectrum exhibits a more pronounced evolution for the equilateral configuration.  
The LC bispectrum remains positive for the entire redshift range wheras for the $\FX=46.4,\ \MHMIN=10^{10}\ \MSUN$ model  the LC bispectrum undergoes a negative to positive transition at higher redshift $z\approx15$ than the corresponding coeval bispectrum at $z\approx13.5$.
For the squeezed-limit configuration, considering the same moderate X-ray efficiency model, we find that the LC bispectrum transitions from negative to positive at a considerably higher redshift $z \approx16$ than its coeval counterpart and remains positive over a longer redshift interval. This behaviour can be attributed to the fact that an LC simulation centred at a high redshift encompasses stages ranging from the early to the more advanced phases of CD. Consequently, the LC bispectrum centred at a high redshift is dominated by large X-ray heated regions, driving it towards positive values. Similarly, during the subsequent positive-to-negative transition, the presence of large, heated regions on the far side of the LC box can significantly influence the bispectrum. This modifies the redshift at which this transition occurs. The LC effect also leads to a substantial suppression of the bispectrum amplitude compared to the coeval case in this model. The ratio of the coeval to LC bispectrum amplitudes for this model with $\FX=46.4$  reaches up to $\approx 3$ for the equilateral-triangle configuration, whereas it can be as high as $\approx 25$ for the squeezed-limit configuration, except near the transition redshift.

\begin{figure}[htbp]
\centering
\includegraphics[width=\textwidth]{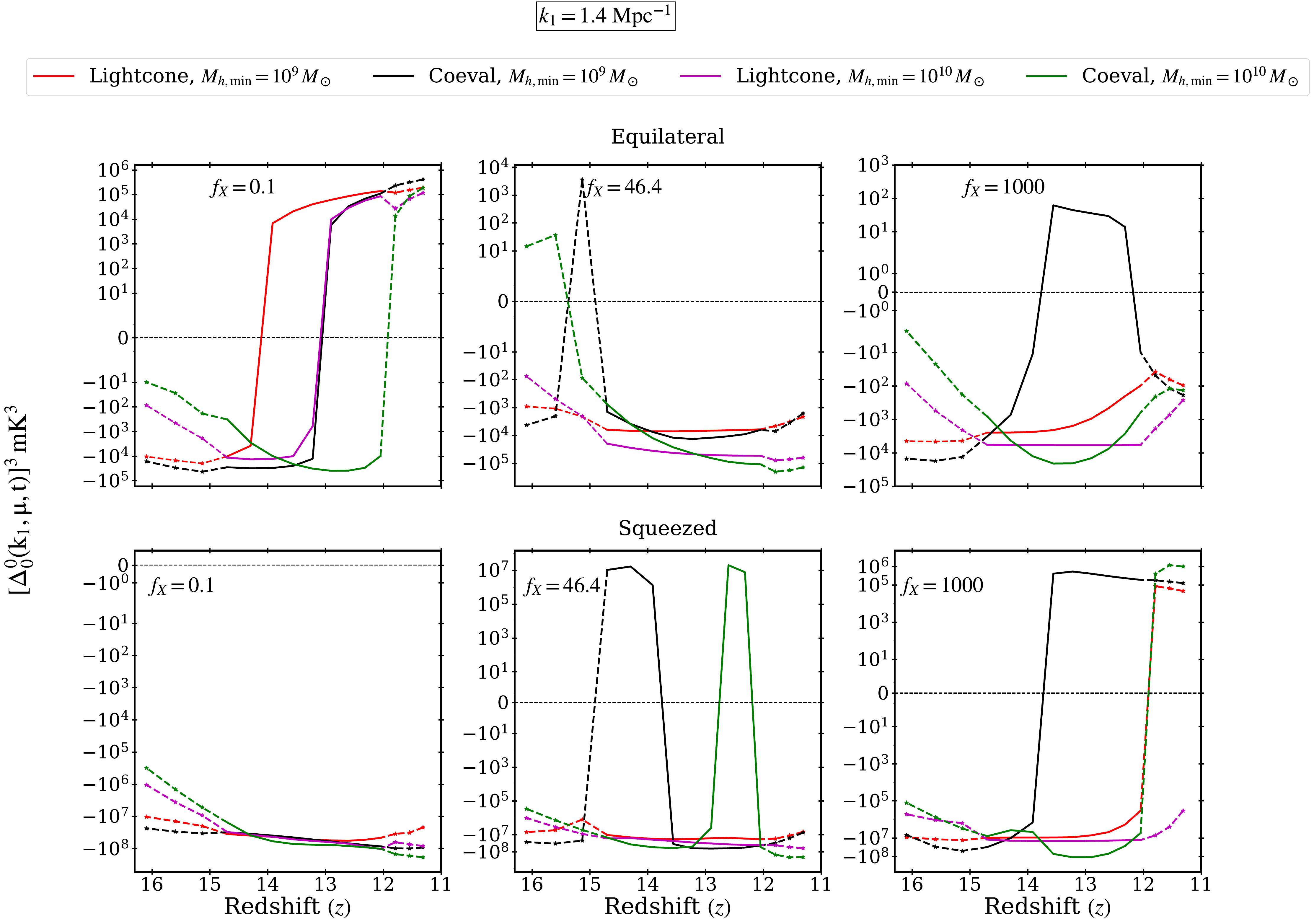}
\caption{Same as Fig.\ref{fig:bisp_k1_0.24} for the scale $\mathrm{k_1=1.4\ Mpc^{-1}}$}
\label{fig:bisp_k1_1.4}
\end{figure}

For $\FX=1000$, the high X-ray efficiency leads to rapid heating of the neutral IGM. For equilateral configuration, we find that the bispectra of both the coeval and LC cubes become positive at high redshifts. 
The LC bispectrum is much more smoother at the higher redshifts whereas, the coeval one has more pronounced features and declines rapidly towards zero. The coeval bispectrum becomes negative at around $z\approx12.3$ whereas, the LC one becomes negative around redshift $z\approx11.8$. Thus, similar to the $\FX=46.4$ model, the LC effect delays the transition to negative values. This behavior indicates that the rapid evolution of the 21-cm signal across the LC volume broadens the redshift interval over which the equilateral bispectrum remains positive. In the squeezed-limit case both the coeval and LC bispectrum remains negative almost for the entire range of redshift span for $\MHMIN = 10^9 \, \MSUN$. However, for $\MHMIN=10^{10} \, \MSUN$, the LC bispectrum remains positive in the redshift range $12-15$, whereas, the coeval bispectrum remains positive for a narrower redshift interval between $13-14.5$. As in the previous two cases, the LC effect suppresses the bispectrum amplitude relative to the coeval case at both higher and lower redshifts. For instance, the ratio of the coeval to LC bispectrum amplitudes reaches approximately $\approx 12$ for the model with $M_{\rm h,min}=10^9$ $\MSUN$ and $\approx 50$ for the model with $M_{\rm h,min}=10^{10}$ $\MSUN$ for squeezed-limit triangle configuration. However, an opposite trend is observed over the redshift range $z\approx12-14$, where the LC bispectrum is enhanced relative to its coeval counterpart. Note that the above ratios are evaluated at redshifts away from the transition redshifts. At transition redshift the bispectrum approaches zero, and the ratio becomes large which is not meaningful.

Fig.\ref{fig:bisp_k1_1.4} shows the LC and coeval $\DTB$ bispectra evolution at a small scale $k_1=1.4$ Mpc$^{-1}$. For the $\FX=0.1,\ \MHMIN=10^9 \, \MSUN$ model the transition from negative to positive equilateral bispectrum is around $z\approx14$ and $\approx13$ for LC and coeval $\DTB$ respectively. For the massive halo mass model with the same $\FX$ value the transition for the LC bispectrum is at $z\approx13$ which is earlier compared to the large scale evolution whereas, for the coeval one it is at $z\approx12$ similar to the large scale evolution. For squeezed-limit configuration, the LC and coeval bispectra remain negative for the entire redshift range explored for both the models. In the moderate heating model with $\FX=46.4$, the LC bispectrum remains negative throughout the redshift range for both triangle configurations. For the higher heating efficiency model with $\FX=1000$ the LC bispectrum is also negative. However, at this small scale and highly efficient heating model, we notice an interesting feature for \(M_{h,\rm min}=10^9\,\MSUN\) in the equilateral-triangle configuration. The coeval bispectrum becomes positive over a narrow redshift interval, approximately between \(z\approx14\) and \(z\approx12\). On the other hand, the corresponding LC bispectrum does not exhibit this positive feature. This is because the LC effect smooths out the redshift evolution of the coeval bispectrum, thereby erasing out the positive signal. For the model with $\FX=1000,\ \MHMIN=10^{9}\, \MSUN$ in squeezed-limit triangle configuration, the LC bispectrum becomes positive at lower redshift $z\approx12$ compared to the coeval one which is around $z\approx14$. We also find that, at small scale, the ratio between the coeval and LC bispectra  reaches up to $\approx8$ for the squeezed-limit triangle configuration for $(\FX=1000,\ \MHMIN=10^{10}\,\MSUN)$.

\subsection{Impact of Light-Cone Effects on Bispectrum Sign Reversals}
\label{sec:4.4}

Previous studies have demonstrated that the bispectrum, when plotted with redshift, can exhibit successive sign reversals. These changes are associated with the successive transitions from the Ly-$\alpha$ coupling-dominated era to the X-ray heating era and finally to the photoionization era \citep{Kamran_2022}. These sign reversals can therefore serve as useful markers of the underlying astrophysical processes \cite{kamran2021}. However, the extent to which LC effects modify these sign reversals, and thereby influence the identification of the dominant astrophysical processes at different stages of CD, remains an open question.

We examine redshift evolution for both equilateral and squeezed-limit bispectrum at two characteristic scales, $k_1=0.24\ \mathrm{Mpc}^{-1}$ and $1.4\ \mathrm{Mpc}^{-1}$, corresponding to large and small spatial scales, respectively, in Figs \ref{fig:bisp_k1_0.24} and \ref{fig:bisp_k1_1.4}. In most cases, we find that, on large scales, the negative-to-positive transition of the bispectrum, associated with the transition from the Ly-$\alpha$  coupling-dominated regime to the X-ray heating-dominated regime, occurs at a higher redshift in the LC case compared to the coeval case. Conversely, the subsequent positive-to-negative transition, which occurs at lower redshifts and indicates the transition from the X-ray heating-dominated phase to the photoionization-dominated stage, is delayed in the LC case compared to the coeval case. For example, in the model with $\FX=46.4,\ \MHMIN=10^9 \, \MSUN$, the squeezed-limit triangle bispectrum exhibits transitions from negative to positive and subsequently from positive to negative values at $z \approx 15.8$ and $z \approx 11.8$ respectively. In the coeval case the corresponding transitions are at $z\approx15$ and $z\approx12.6$ respectively indicating a shift of approximately $\Delta z\approx0.8$ in both transitions due to LC evolution. Similar results are also seen in other models. At small scale corresponding to $k_1=1.4 \, {\rm Mpc^{-1}}$, for the same model and triangle configuration mentioned above the LC bispectrum remains negative throughout, though there is a sign changing feature in the coeval one. In some cases, one of the sign reversals is not observed within the redshift range over which we estimate the LC bispectrum. Overall, our results demonstrate that LC effects can significantly shift the redshifts at which bispectrum sign reversals occur. Therefore, accounting for LC effects is essential for reliably identifying and interpreting the different astrophysical phases of CD and Reionization. Otherwise, such interpretations may be systematically biased. 
 

\section{Summary and discussions }
\label{sec:5}
During the CD, the presence of large Ly-$\alpha$ coupled, X-ray heated, and ionized regions make the HI 21-cm signal strongly non-Gaussian. Furthermore, this non-Gaussianity evolves very rapidly with redshift. This is primarily because the duration of CD is relatively short. Moreover, two major physical processes, namely Ly-$\alpha$ coupling and X-ray heating, successively dominate during this epoch, leading to a dramatic evolution of the HI 21-cm signal. Consequently, the LC effects on the three-dimensional non-Gaussian HI 21-cm signal are expected to be particularly strong. In this work, we investigate the impact of LC effects on the HI 21-cm bispectrum using numerical simulations. We consider six different scenarios, encompassing weak, moderate, and strong X-ray heating, each with two different minimum dark matter halo masses: $M_{\rm h,min} =10^9\,\MSUN$ and $M_{\rm h,min} = 10^{10}\,\MSUN$. These scenarios collectively cover a broad range of possible conditions during CD. In addition, while modelling the HI differential brightness temperature, 
we account for the HI 21-cm optical depth and its higher-order contributions, which can significantly modify the non-Gaussianity in the signal during the CD \citep{Nasreen_2025}.

We first generate LC simulations using $23$ coeval cubes, covering all the major phases of CD, from the emergence of the first luminous sources and the onset of Ly-$\alpha$ coupling to X-ray heating and the beginning of reionization, over the redshift range $z\approx18$-$10$. Our results show that the PDFs of the HI differential brightness temperature generally exhibit broader distributions in 3D LC volumes due to contributions from different evolutionary stages along the LoS.  We also find, for the strong X-ray heating model, the LC PDF distribution remains negatively skewed even when the corresponding coeval distribution becomes positively skewed. This behaviour is also reflected in our estimates of the skewness. We find that the difference between the LC and coeval skewness is more pronounced during period of rapid signal evolution. For the weak X-ray heating models, $(\FX=0.1,\ \MHMIN=10^9\,\MSUN)$ and $(\FX=0.1,\ \MHMIN=10^{10}\,\MSUN)$, the percentage differences can reach approximately $\approx 100\%$ and $\approx 70\%$, respectively, except near the transition redshift. For the moderate X-ray heating models, $(\FX=46.4,\ \MHMIN=10^9\,\MSUN)$ and $(\FX=46.4,\ \MHMIN=10^{10}\,\MSUN)$, the corresponding differences can be as large as $\approx 50\%$ and $\approx 75\%$, respectively. In the strong X-ray heating scenarios, corresponding to $(\FX=1000,\ \MHMIN=10^9\,\MSUN)$ and $(\FX=1000,\ \MHMIN=10^{10}\,\MSUN)$, the LC and coeval skewness values can differ by up to $\approx 140\%$ and $\approx 150\%$, respectively, except near the transition redshifts.

In general, when the HI 21-cm signal evolves gradually, neighboring slices along the LoS possess relatively similar statistical properties, and the LC results remain closer to their coeval counterparts. In contrast, during the period of rapid signal evolution, the LC combines slices corresponding to substantially different stages of cosmic evolution, resulting in stronger LC effects. Such mixing also smooths the redshift evolution of various statistical quantities, including the skewness and bispectrum.

We then investigate the redshift evolution of the bispectrum  both for equilateral and squeezed-limit triangle configurations throughout the CD. We consider two characteristic scales, $k_1 = 0.24\,\mathrm{Mpc}^{-1}$ and
$1.4\,\mathrm{Mpc}^{-1}$, corresponding to large and small spatial scales respectively. For the scale corresponding to $k_1=0.24\,\mathrm{Mpc}^{-1}$, we find that for all the CD models the LC bispectrum is considerably suppressed in magnitude compared to the coeval bispectrum for both equilateral and squeezed-limit configurations. At the small scale, $k_1=1.4\,\mathrm{Mpc}^{-1}$, we can see a different behaviour compared to the large scale. For $\FX=0.1$, in the LC case for both halo-mass
models the squeezed-limit bispectrum remains negative throughout the redshift range. For $\FX=46.4$, the LC bispectrum remains negative in both configurations. For $\FX=1000$, it also remains negative, except for the
$\MHMIN=10^9\,\MSUN$ model in the squeezed
configuration, where the LC bispectrum becomes positive at a lower redshift than the coeval bispectrum.

The comparison between the coeval and LC bispectra shows a scale and configuration-dependent difference, which becomes particularly pronounced during periods of rapid astrophysical evolution. At large scales, the ratio between the coeval and LC bispectrum reaches values as high as $\approx50$ in the squeezed configuration for model $\FX=1000,\ \MHMIN=10^{10}\,\MSUN$, while at small scales it reaches up to $\approx8$ for the same triangle configuration for $(\FX=1000,\ \MHMIN=10^{10}\,\MSUN)$. 
For the moderate and weak X-ray efficiency models, the LC bispectrum is suppressed by factors up to $\approx 25$ and $\approx 12$, respectively, for the squeezed-limit triangle configurations, respectively. 
These comparisons are made away from the transition redshifts to avoid unusually large ratios near bispectrum zero crossings.

We further find that the LC effect significantly shifts the redshifts at which the bispectrum transitions from negative to positive values and vice versa. Specifically, the transition from negative to positive bispectrum values, corresponding to the onset of X-ray heating following the Ly$\alpha$ coupling-dominated phase, takes place at a higher redshift in the LC case than in the coeval case. In contrast, the subsequent transition from positive to negative values, associated with the onset of photoionization following the X-ray heating-dominated phase, occurs at a lower redshift in the LC case, indicating a delay relative to the coeval evolution. 

From the above discussion, we see that due to the LC effect, the HI 21-cm skewness and bispectrum amplitudes are strongly suppressed during Cosmic Dawn. In particular, the large-scale bispectrum can be suppressed by up to a factor of $50$. Furthermore, the redshifts at which the bispectrum changes sign also shift significantly. Therefore, the LC effect must be taken into account for the proper modeling of skewness and the bispectrum during Cosmic Dawn. Otherwise, the interpretation of the observed non-Gaussianity will be heavily biased.

\section*{Data Availability}
The data underlying this work will be shared upon reasonable request to the corresponding author.

\section{Acknowledgments}
IN acknowledges financial support from the DST-WISE Fellowship (DST/WISE-PhD/PM/2023/104), Govt. of India. KKD, AM acknowledge financial support from ANRF (Govt. of India) under the ARF program (File
Number: ANRF/ARG/2025/004594/PS). SS acknowledges financial support from the Senior Research Fellowship of the University Grants Commission, Govt. of India, under Ref. No. 231620034527. The computational work is performed using the computing facility supported by the DST-FIST program, Government of India, provided to the Department of Physics, Jadavpur University (Sanction No. SR/FST/PS-1/2022/219(C)).


\bibliographystyle{JHEP}
\bibliography{biblio}

\end{document}